\documentclass[aps,pra,twocolumn,10pt]{revtex4-2}

\usepackage{amsmath,amssymb,amsthm}
\usepackage{bm,units}
\usepackage{nicefrac}
\usepackage{dsfont}
\usepackage{mathrsfs}
\usepackage{braket}
\usepackage{physics}
\usepackage{commath}

\usepackage{tikz}
\usetikzlibrary{arrows.meta,positioning,calc}

\usepackage{orcidlink}
\usepackage{hyperref}

\newcommand{\isodiff}{\mathop{}\!\mathrm{d}}

\newtheorem{lemma}{Lemma}
\newtheorem{theorem}[lemma]{Theorem}
\newtheorem{corollary}[lemma]{Corollary}

\theoremstyle{definition}
\newtheorem{definition}{Definition}
\begin{document}
\title{Agent-resolved certification of quantum teleportation}
\author{Barry C. Sanders\,\orcidlink{0000-0002-8326-8912}}
\email{sandersb@ucalgary.ca}
\affiliation{Institute for Quantum Science and Technology,
University of Calgary, Alberta T2N 1N4, Canada}

\date{Published 1 December 2026}
\preprint{Published in Physical Review A (2026)}
\begin{abstract}
Quantum teleportation can exhibit nonclassical input--output performance
without specifying which supplied resources were operationally used by
the designated teleporting agents. We formulate this distinction as an
agent-resolved adversarial certification problem involving a trusted
certifier, sender, receiver, and resource supplier, with the latter
three unrestricted within the specified communication architecture.
We define operational nonuse of the supplied resource independently for the sender and receiver and prove that nonuse by either agent, or supply of any separable resource, reduces the induced input-output channel to an entanglement-breaking channel. A four-state tetrahedral test evaluates the Haar-averaged teleportation fidelity exactly, yielding the common tight bound $P_{\mathrm{acc}}\leq\nicefrac23$ for all three adversarial alternatives. Consequently, exceeding this threshold simultaneously certifies that the supplied resource is entangled and that both teleporting agents operationally use their respective resource subsystems.
For two-qubit resources, violation of the criterion is achievable for
every entangled state when deterministic one-way local operations and classical communication preprocessing is
allowed.
We further incorporate characterised imperfections of the trusted certifier and derive a finite-sample bound valid against adaptive strategies with memory.
This agent-resolved framework gives the teleportation-fidelity benchmark a direct operational certification meaning.
\end{abstract} 
\maketitle
\begin{center}
\small Published in \textit{Physical Review A} (1 December 2026).\\
Version of record: \href{https://doi.org/10.1103/kw4p-mrj3}{doi:10.1103/kw4p-mrj3}.
\end{center}
\section{Introduction}
\label{sec:introduction}
Quantum teleportation transfers a quantum state between spatially
separated parties using prior shared entanglement and classical
communication~\cite{BBC+93} and has become a fundamental primitive of
quantum information processing~\cite{PhysRevLett.81.5932,Gottesman1999,
PEW+15,HGL+23}. Experimental performance is commonly assessed through
an average input--output fidelity, but the certification meaning of a
fidelity threshold depends on the resources and information available
to competing strategies~\cite{BFK01,GG01,
HorodeckiHorodeckiHorodecki1999}. Fidelity alone therefore does not
specify what physical conclusion has been established, a limitation
emphasized in several analyses of quantum teleportation~\cite{JBS02,BussandriBosykToscano2024}.

We address this question through an agent-resolved adversarial
formulation of teleportation certification.
We distinguish four agents: trusted certifier~\(C\),
sender~\(A\), receiver~\(B\), and resource supplier~\(D\). Our trust
model differs from fully device-independent certification~\cite{BowlesEtAl2018}: \(C\)'s preparations and final measurements are
trusted and characterised, whereas the internal actions of \(A\), \(B\),
and \(D\) are unrestricted within the communication architecture. It is
closer in this respect to trusted-input and measurement-device-independent
approaches, in which characterised quantum inputs permit certification
despite uncharacterised internal devices~\cite{RossetBuscemiLiang2018,SupicEtAl2020,MaoEtAl2020}.

We therefore formulate three separate adversarial alternatives. An
entangled state may be supplied by~\(D\) without being operationally
used by one of the teleporting agents, whereas both agents may act on
their supplied subsystems even when the resource itself is separable.
We define nonuse by~\(A\) and nonuse by~\(B\) directly as factorization
properties of the induced conditional states and channels, without
prescribing internal circuits or particular cheating strategies, and
treat separability of the resource supplied by~\(D\) as a third,
logically distinct null hypothesis. The certification problem is thus
agent resolved: it asks not only whether a nonclassical resource or
channel is present, but what an observed teleportation score implies
about the operational participation of the individual agents.
The resulting certification question therefore goes beyond simple
fidelity benchmarking.

Cavalcanti, Skrzypczyk, and \v{S}upi\'c showed
that nonclassical teleportation witnesses can certify data incompatible
with a separable shared resource and can reveal every entangled state~\cite{CavalcantiSkrzypczykSupic2017}. Trusted-input and
measurement-device-independent approaches can likewise certify
non-entanglement-breaking channels and underlying quantum resources
despite uncharacterised internal devices~\cite{RossetBuscemiLiang2018,SupicEtAl2020,MaoEtAl2020}.
These approaches establish whether a resource, channel, or observed
teleportation behaviour is nonclassical. They do not, however, resolve
a different operational question: whether each designated teleporting
agent actually uses the particular resource subsystem supplied to that
agent.

\begin{figure}
\centering
\begin{tikzpicture}[
    >=Latex,
    hypothesis/.style={
        draw,
        rounded corners,
        minimum width=2.15cm,
        minimum height=0.78cm,
        align=center,
        font=\small
    },
    consequence/.style={
        draw,
        rounded corners,
        minimum width=2.55cm,
        minimum height=0.82cm,
        align=center,
        font=\small
    },
    certificate/.style={
        draw,
        rounded corners,
        minimum width=3.05cm,
        minimum height=1.02cm,
        align=center,
        font=\small
    },
    arrow/.style={
        ->,
        thick
    }
]

% Agent-resolved null hypotheses
\node[hypothesis] (HA) {
    sender nonuse\\[-1mm]
    \(H_A\)
};

\node[hypothesis, below=0.32cm of HA] (HB) {
    receiver nonuse\\[-1mm]
    \(H_B\)
};

\node[hypothesis, below=0.32cm of HB] (HD) {
    separable resource\\[-1mm]
    \(H_D\)
};

% Common channel consequence
\node[consequence, right=0.65cm of HB] (EB) {
    entanglement-breaking\\[-1mm]
    channel \(\Lambda_\omega\)
};

% Common observable bound
\node[consequence, below=0.48cm of EB] (bound) {
    \(P_{\mathrm{acc}}\leq\nicefrac23\)\\[-1mm]
    tight common bound
};

% Contrapositive certification statement
\node[certificate, below=0.65cm of bound] (cert) {
    violation: \(P_{\mathrm{acc}}>\nicefrac23\)\\[-1mm]
    \(\Downarrow\)\\[-1mm]
    entangled resource\\[-1mm]
    \(+\) sender use \(+\) receiver use
};

% Forward implications under the null hypotheses
\draw[arrow] (HA.east) -- (EB.west);
\draw[arrow] (HB.east) -- (EB.west);
\draw[arrow] (HD.east) -- (EB.west);

\draw[arrow] (EB) -- (bound);

\end{tikzpicture}

\caption{Agent-resolved certification logic.
Sender nonuse~\(H_A\), receiver nonuse~\(H_B\), and supply of a
separable resource~\(H_D\) are distinct operational alternatives, but
each forces the induced input--output channel into the
entanglement-breaking class and hence obeys the same tight teleportation
bound \(P_{\mathrm{acc}}\leq\nicefrac23\).
Violation of this bound therefore excludes all three alternatives
simultaneously, certifying an entangled supplied resource together with
its operational use by both teleporting agents.}
\label{fig:nulls}
\end{figure}
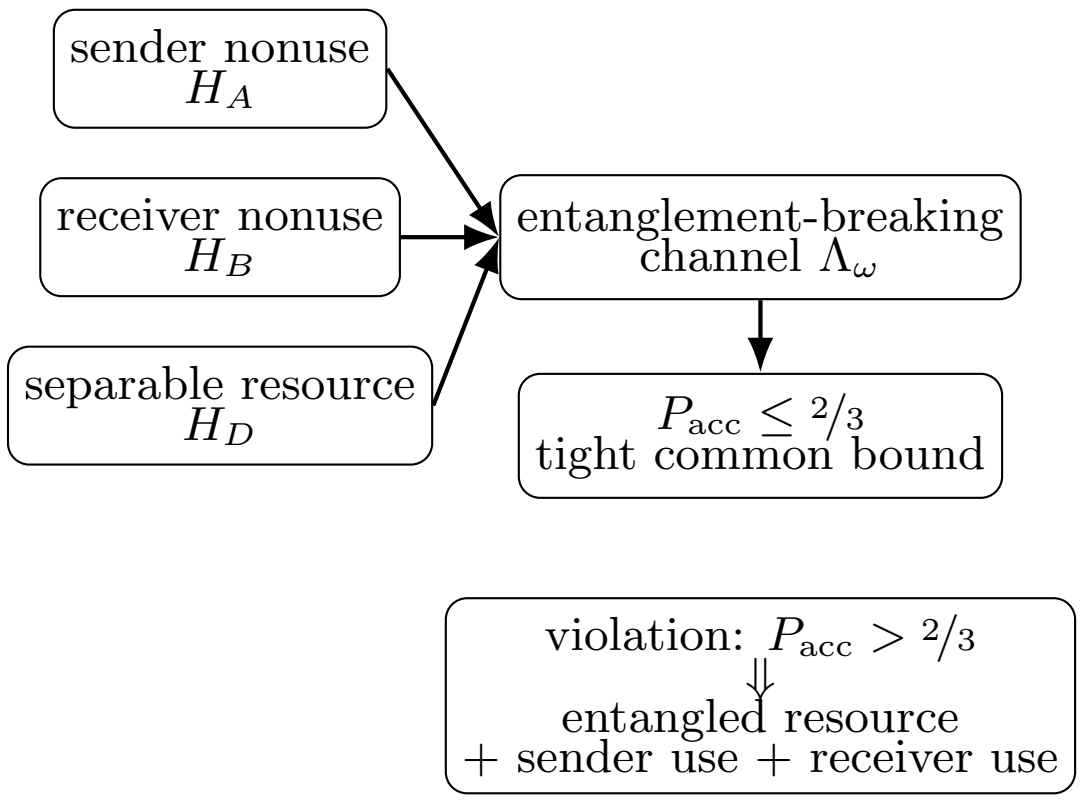

For single-qubit teleportation these three alternatives admit a common
reduction.
The certifier uses four tetrahedral input states, which form
a qubit complex projective \(2\)-design~\cite{RenesEtAl2004,KlappeneckerRotteler2005}, so the experimentally
defined acceptance probability equals the Haar-averaged teleportation
fidelity exactly. We prove that operational nonuse by either
teleporting agent, or supply of any separable resource, makes the
induced input-output channel entanglement breaking. Consequently all
three adversarial alternatives obey the same tight bound
\begin{equation}
    P_{\mathrm{acc}}\leq\nicefrac23.
\end{equation}
Thus one experimentally accessible number simultaneously rules out
three different physical explanations of the observed teleportation.
A score above this threshold therefore certifies simultaneously that
\(D\) supplied entanglement and that both~\(A\) and~\(B\) operationally
used their respective supplied subsystems. By contrast,
\(\nicefrac12\) corresponds to the stricter information-oblivious class
in which the effective output is independent of the input. The two
thresholds thereby acquire distinct operational meanings within a
single adversarial framework.
Figure~\ref{fig:nulls} summarizes this agent-resolved certification
logic.

For two-qubit resources, the criterion becomes complete when
deterministic one-way LOCC preprocessing is allowed: every entangled
two-qubit state can then attain fidelity greater than~\(\nicefrac23\),
by established results on optimal teleportation fidelity~\cite{HorodeckiHorodeckiHorodecki1999,VerstraeteVerschelde2003}.
Finally, we allow characterised imperfections in the trusted
certifier's state preparation and measurement and derive a finite-sample
martingale bound valid against adaptive strategies with memory. The
resulting framework separates certification of the supplied resource
from certification of its agent-resolved operational use, giving the
teleportation-fidelity threshold an explicit operational meaning.
\section{Adversarial certification}
\label{sec:certification}
We now formulate teleportation certification as an adversarial game.
The certifier controls the input preparation and output test, while the
remaining agents are constrained only by the specified communication
architecture. The objective is not to identify how an agent might cheat,
but to determine which resource claims are logically implied by an
observed score. We begin by defining the single-round game and its
induced input-output channel.

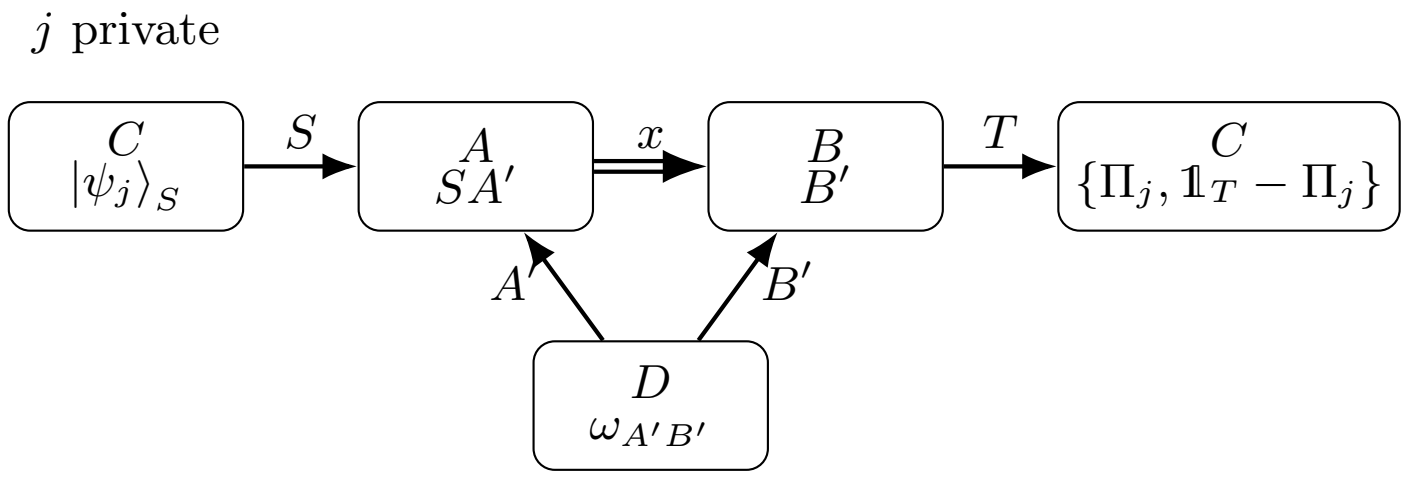
\begin{figure}
\centering
\begin{tikzpicture}[
    >=Latex,
    node distance=1.15cm and 0.75cm,
    agent/.style={
        draw,
        rounded corners,
        minimum width=1.55cm,
        minimum height=0.85cm,
        align=center
    },
    qarrow/.style={
        ->,
        thick
    },
    carrow/.style={
        ->,
        double,
        double distance=1.2pt,
        thick
    }
]

% Main protocol line
\node[agent] (Cprep) {
    \(C\)\\[-1mm]
    \(\ket{\psi_j}_S\)
};

\node[agent, right=of Cprep] (A) {
    \(A\)\\[-1mm]
    \(SA'\)
};

\node[agent, right=of A] (B) {
    \(B\)\\[-1mm]
    \(B'\)
};

\node[agent, right=of B] (Ctest) {
    \(C\)\\[-1mm]
    \(\{\Pi_j,\mathds1_T-\Pi_j\}\)
};

% Resource supplier
\node[agent, below=1.15cm of $(A)!0.5!(B)$] (D) {
    \(D\)\\[-1mm]
    \(\omega_{A'B'}\)
};

% Quantum input and output
\draw[qarrow]
    (Cprep) -- node[above] {\(S\)} (A);

\draw[qarrow]
    (B) -- node[above] {\(T\)} (Ctest);

% Classical communication
\draw[carrow]
    (A) -- node[above] {\(x\)} (B);

% Resource distribution
\draw[qarrow]
    (D) -- node[left, pos=0.55] {\(A'\)} (A);

\draw[qarrow]
    (D) -- node[right, pos=0.55] {\(B'\)} (B);

% Private-choice annotation
\node[above=0.20cm of Cprep] {\(j\) private};

\end{tikzpicture}
\caption{Adversarial teleportation game.
The trusted certifier~\(C\) privately chooses \(j\) and prepares the
input state~\(\ket{\psi_j}_S\), with
\(\Pi_j=\ketbra{\psi_j}\). After the protocol, \(C\) receives the
output system~\(T\) from~\(B\) and performs the binary projective
measurement \(\{\Pi_j,\mathds1_T-\Pi_j\}\), accepting upon obtaining
the outcome associated with~\(\Pi_j\). The resulting average
acceptance probability is \(P_{\mathrm{acc}}\).
Sender~\(A\) and receiver~\(B\) receive subsystems \(A'\) and \(B'\),
respectively, of the resource \(\omega_{A'B'}\) supplied by~\(D\);
only the classical variable~\(x\) may be communicated from~\(A\) to
\(B\).}
\label{fig:game}
\end{figure}

\begin{definition}[Adversarial teleportation game]
\label{def:game}
Let \(C\) be a trusted certifier who chooses \(j\in\{0,1,2,3\}\)
uniformly at random and privately prepares the single-qubit state
\(\ket{\psi_j}_S\), with rank-one projector
\(\Pi_j:=\ketbra{\psi_j}\), where the four states form the tetrahedral
ensemble~\cite{RenesEtAl2004} satisfying
\begin{equation}
    \tr(\Pi_j\Pi_k)=\nicefrac13,\; j\neq k.
    \label{eq:tetrahedron}
\end{equation}
Independently of \(C\), 
resource supplier \(D\) distributes an arbitrary two-qubit state \(\omega_{A'B'}\) to sender~\(A\) and receiver~\(B\).
The certifier sends \(S\) to \(A\), who may act jointly on \(SA'\) 
and send a classical variable \(x\in\{0,1,2,3\}\) to~\(B\).
Conditioned on \(x\), \(B\) may act on \(B'\) and returns a single-qubit system \(T\) to \(C\). No quantum communication from~\(A\) to~\(B\) is permitted, and \(x\) is their only communication during the game.
Finally, \(C\) performs the binary measurement \(\{\Pi_j,\mathds1_T-\Pi_j\}\) on \(T\) and accepts upon obtaining the outcome associated with \(\Pi_j\).
\end{definition}
\noindent
Figure~\ref{fig:game} depicts the communication architecture of the
adversarial teleportation game.

The relevant question is therefore not how the internal devices are
implemented, but whether the observable strategy factorizes in a way
that makes either supplied subsystem operationally dispensable.
We now represent the most general strategy compatible with
Definition~\ref{def:game}, without imposing any internal circuit
realisation on~\(A\) or \(B\). As~\(A\) communicates only the
classical outcome~\(x\), her action relevant to the game is represented
by a POVM \(\{E_x\}_{x=0}^3\) on \(SA'\)~\cite{NC10}, with
\(\sum_xE_x=\mathds1_{SA'}\).
For an arbitrary input state
\(\rho\in\mathsf{D}(\mathscr{H}_S)\), define the subnormalised
conditional state available to~\(B\) by
\begin{equation}
    \widetilde{\tau}_{B'|x}(\rho)
    :=
    \tr_{SA'}\!\left[
        (E_x\otimes\mathds1_{B'})
        (\rho\otimes\omega_{A'B'})
    \right],
\end{equation}
whose trace
\begin{equation}
    p(x|\rho)
    :=
    \tr\!\left[\widetilde{\tau}_{B'|x}(\rho)\right]
\end{equation}
is the probability that~\(A\) announces \(x\).

For each announcement \(x\), \(B\) applies an arbitrary conditional CPTP
map
\begin{equation}
    \mathcal{R}_x:
    \mathsf{L}(\mathscr{H}_{B'})
    \rightarrow
    \mathsf{L}(\mathscr{H}_T).
\end{equation}
The complete adversarial strategy therefore induces the qubit channel
\begin{equation}
    \Lambda_{\omega}(\rho)
    :=
    \sum_{x=0}^3
    \mathcal{R}_x\!\left[
        \widetilde{\tau}_{B'|x}(\rho)
    \right].
    \label{eq:induced-channel}
\end{equation}
For the tetrahedral test ensemble, the acceptance probability averaged
over the certifier's private choice is
\begin{equation}
    P_{\mathrm{acc}}(\Lambda_{\omega})
    :=
    \frac14\sum_{j=0}^3
    \tr\!\left[
        \Pi_j\Lambda_{\omega}(\Pi_j)
    \right].
    \label{eq:acceptance}
\end{equation}
We refer to \(P_{\mathrm{acc}}\) as the adversarial teleportation score.
Each summand is a Born probability, so
\(0\leq P_{\mathrm{acc}}(\Lambda_{\omega})\leq1\).

The game specifies what the agents may do, but certification requires
operational hypotheses describing which resources they actually use.
We therefore avoid classifying agents as honest or dishonest according
to particular implementations. Instead, we define nonuse by
factorization properties of the conditional state and induced output
that are independent of any circuit representation. These properties,
together with separability of the supplied resource, define the three
agent-resolved null hypotheses.
\begin{definition}[Agent-resolved resource hypotheses]
\label{def:hypotheses}
For the adversarial teleportation game,
let
\(\tau_{B'}:=\tr_{A'}\omega_{A'B'}\).
Let \(\mathsf{SEP}(A':B')\) denote the set of states separable across
the bipartition \(A':B'\). We define the agent-resolved nonuse
hypotheses~\(H_A\) and~\(H_B\), and the separable-resource
hypothesis \(H_D\), respectively, by
\begin{align}
    H_A:\;&
    \widetilde{\tau}_{B'|x}(\rho)
    =
    p(x|\rho)\tau_{B'}
    &&\forall\,\rho,x,
    \label{eq:HA}\\
    H_B:\;&
    \mathcal{R}_x\!\left[
        \widetilde{\tau}_{B'|x}(\rho)
    \right]
    =
    p(x|\rho)\sigma_x
    &&\forall\,\rho,x,
    \label{eq:HB}\\
    H_D:\;&
    \omega_{A'B'}\in\mathsf{SEP}(A':B').
    \label{eq:HD}
\end{align}
where each \(\sigma_x\in\mathsf{D}(\mathscr{H}_T)\) is independent of \(\rho\).
We say that \(A\) (\(B\)) operationally uses the subsystem supplied by
\(D\) when \(H_A\) (\(H_B\)) fails.
\end{definition}
The three hypotheses concern different operational interfaces and need
not be nested. Their factorization conditions also admit a standard
information-theoretic interpretation. Introduce a reference~\(R\)
purifying the input and a classical register~\(X\) storing \(A\)'s
announcement. Under~\(H_A\), the conditional state of \(B'\) is the
same state~\(\tau_{B'}\) for every input and announcement, so \(B'\) is
decoupled from the joint system~\(RX\).
Under~\(H_B\), once \(A\)'s classical announcement \(x\) is specified,
the state returned by \(B\) is independent of the input: all remaining
input dependence is carried only by the classical distribution of
\(x\).
Thus \(H_A\) expresses complete decoupling at the sender-to-receiver
resource interface, whereas \(H_B\) expresses absence of residual
input dependence at the receiver output once the classical
announcement is specified. These conditions are stronger and more
task-specific than ordinary no-signalling~\cite{BeckmanEtAl2001}:
indeed, \(B\)'s unconditional marginal is independent of \(A\)'s local
action even when the conditional states
\(\widetilde{\tau}_{B'|x}(\rho)\) depend strongly on the input.
Hypothesis~\(H_D\), by contrast, constrains the supplied resource
itself rather than either agent's operational use of it. Rejecting the
three hypotheses therefore has distinct agent-resolved meanings, even
though we show below that each imposes the same bound on the observable
score.
\section{Certification results}
\label{sec:results}
We now derive the certification consequences of the adversarial
formulation. We first relate the experimentally observed tetrahedral
score to the Haar-averaged teleportation fidelity. This relation is an
immediate consequence of the established fact that the four
tetrahedral qubit states form a complex projective \(2\)-design
\cite{RenesEtAl2004,KlappeneckerRotteler2005}.
We state the resulting
identity explicitly because it connects the operational score of the
certification game to the fidelity bound used below.
We then derive the common tight bound and its agent-resolved
certification consequences, and establish completeness for two-qubit
resources.
\begin{lemma}[Tetrahedral average fidelity]
\label{lem:tet-fidelity}
For every qubit channel
\(\Lambda:\mathsf{L}(\mathscr{H}_S)\to\mathsf{L}(\mathscr{H}_T)\),
the adversarial teleportation score~\eqref{eq:acceptance} equals the
Haar-averaged input-output fidelity,
\begin{equation}
    P_{\mathrm{acc}}(\Lambda)
    =
    \overline{F}(\Lambda)
    :=
    \int\isodiff\mu(\psi)\,
    \bra{\psi}\Lambda(\ketbra{\psi})\ket{\psi},
    \label{eq:Haar-fidelity}
\end{equation}
where \(\isodiff\mu(\psi)\) is the normalised Haar measure over pure qubit
states.
\end{lemma}
\begin{proof}
By the tetrahedral \(2\)-design identity,
\begin{equation}
    \frac14\sum_{j=0}^{3}\Pi_j^{\otimes2}
    =
    \int\isodiff\mu(\psi)\,\ketbra{\psi}^{\otimes2}
    =
    \frac13\Pi_{\mathrm{sym}},
    \label{eq:tet-2design}
\end{equation}
where \(\Pi_{\mathrm{sym}}\) projects onto the symmetric subspace of two
qubits. Let \(W\) denote the swap operator. Using the swap identity
\begin{equation}
\tr[W(X\otimes Y)]=\tr(XY),
\end{equation}
Eq.~\eqref{eq:acceptance} becomes
\begin{align}
    P_{\mathrm{acc}}(\Lambda)
    &=
    \tr\!\left[
        W(\mathds1\otimes\Lambda)
        \left(
            \frac14\sum_{j=0}^{3}\Pi_j^{\otimes2}
        \right)
    \right] \nonumber\\
    &=
    \tr\!\left[
        W(\mathds1\otimes\Lambda)
        \left(
            \int\isodiff\mu(\psi)\,
            \ketbra{\psi}^{\otimes2}
        \right)
    \right] \nonumber\\
    &=
    \int\isodiff\mu(\psi)\,
    \bra{\psi}\Lambda(\ketbra{\psi})\ket{\psi}
    =
    \overline{F}(\Lambda),
\end{align}
where the second equality follows from
Eq.~\eqref{eq:tet-2design}.
\end{proof}
Thus, for the tetrahedral test, the operationally observed acceptance
probability is exactly the conventional average teleportation fidelity~\cite{BowdreyEtAl2002,Nielsen2002}, rather than an approximation to it.
Here average fidelity is not being used as a surrogate for a worst-case
error rate: in general, average fidelity does not determine such an
operational error measure~\cite{SandersWallmanSanders2016}.
Its role
here follows instead from the certification game itself. The
tetrahedral 2-design makes the experimentally observed acceptance
probability exactly equal to the Haar average, and the null hypotheses
below impose a tight upper bound directly on this same quantity. Average
fidelity is therefore the operational score of the present
certification test, rather than an assumed measure of error probability.

Having identified the observed score with average teleportation
fidelity, we now characterise the channels compatible with the agent-resolved null hypotheses.
Although these hypotheses constrain different parts of the protocol,
they share a common operational consequence: each restricts the
induced input--output channel to the entanglement-breaking class.
\begin{lemma}[Adversarial entanglement-breaking reduction]
\label{lem:EB-reduction}
For the single-qubit adversarial teleportation game,
\begin{equation}
    H_A\lor H_B\lor H_D
    \;\Longrightarrow\;
    \Lambda_{\omega}\in\mathsf{EB}(S:T).
    \label{eq:EB-reduction}
\end{equation}
\end{lemma}
\begin{proof}
We show separately that each hypothesis reduces
Eq.~\eqref{eq:induced-channel} to a measure-and-prepare channel.
First, let
\begin{equation}
    \omega_{A'}:=\tr_{B'}\omega_{A'B'}.
\end{equation}
Define the effective input POVM element associated with announcement
\(x\) by
\begin{equation}
    M_x
    :=
    \tr_{A'}\!\left[
        (\mathds1_S\otimes\omega_{A'}^{1/2})
        E_x
        (\mathds1_S\otimes\omega_{A'}^{1/2})
    \right].
\end{equation}
Then \(M_x\geq0\), \(\sum_xM_x=\mathds1_S\), and
\begin{equation}
    p(x|\rho)=\tr(M_x\rho).
\end{equation}
Thus \(\{M_x\}_x\) is the effective POVM on the input system~\(S\)
induced by \(A\)'s joint measurement and the resource marginal
\(\omega_{A'}\).

If \(H_A\) holds,
Eqs.~(\ref{eq:induced-channel},\ref{eq:HA}) give
\begin{align}
    \Lambda_{\omega}(\rho)
    &=
    \sum_x p(x|\rho)\,
    \mathcal{R}_x(\tau_{B'}) \nonumber\\
    &=
    \sum_x \tr(M_x\rho)\,\sigma_x^{A},
    \label{eq:HA-MP}
\end{align}
where
\begin{equation}
    \sigma_x^{A}:=\mathcal{R}_x(\tau_{B'})
    \in\mathsf{D}(\mathscr{H}_T).
\end{equation}
Equation~\eqref{eq:HA-MP} is measure-and-prepare, so
\(\Lambda_{\omega}\) is entanglement breaking.

If \(H_B\) holds, Eq.~\eqref{eq:HB}, together with
\(p(x|\rho)=\tr(M_x\rho)\), gives
\begin{equation}
    \Lambda_{\omega}(\rho)
    =
    \sum_x\tr(M_x\rho)\,\sigma_x,
    \label{eq:HB-MP}
\end{equation}
which is again measure-and-prepare and hence entanglement breaking.

Finally, suppose \(H_D\) holds. Then the resource supplied by \(D\)
admits a separable decomposition
\begin{equation}
    \omega_{A'B'}
    =
    \sum_k q_k\,\alpha_k\otimes\beta_k,
    \,
    q_k\geq0,\;
    \sum_kq_k=1,
\end{equation}
with
\(\alpha_k\in\mathsf{D}(\mathscr{H}_{A'})\) and
\(\beta_k\in\mathsf{D}(\mathscr{H}_{B'})\).
Define the refined effective input POVM elements
\begin{equation}
    M_{xk}
    :=
    q_k\,
    \tr_{A'}\!\left[
        (\mathds1_S\otimes\alpha_k^{1/2})
        E_x
        (\mathds1_S\otimes\alpha_k^{1/2})
    \right].
\end{equation}
Then \(M_{xk}\geq0\) and
\begin{equation}
    \sum_{x,k}M_{xk}=\mathds1_S.
\end{equation}
Thus \(\{M_{xk}\}_{x,k}\) is a POVM on \(S\), refined by the
separable-component label~\(k\).
Substitution of the separable decomposition into the conditional state
yields
\begin{equation}
    \widetilde{\tau}_{B'|x}(\rho)
    =
    \sum_k
    \tr(M_{xk}\rho)\,\beta_k.
\end{equation}
Consequently,
\begin{align}
    \Lambda_{\omega}(\rho)
    &=
    \sum_{x,k}
    \tr(M_{xk}\rho)\,
    \mathcal{R}_x(\beta_k) \nonumber\\
    &=
    \sum_{x,k}
    \tr(M_{xk}\rho)\,\sigma_{xk}^{D},
    \label{eq:HD-MP}
\end{align}
where
\begin{equation}
    \sigma_{xk}^{D}:=\mathcal{R}_x(\beta_k)
    \in\mathsf{D}(\mathscr{H}_T).
\end{equation}
Thus \(\Lambda_{\omega}\) is measure-and-prepare and therefore
entanglement breaking under \(H_D\) as well.
In each case, therefore, \(\Lambda_{\omega}\) admits a
measure-and-prepare representation. Such channels are precisely the
entanglement-breaking channels~\cite{HorodeckiShorRuskai2003}, which
proves Eq.~\eqref{eq:EB-reduction}.
\end{proof}
Lemma~\ref{lem:EB-reduction} is the structural core of the
agent-resolved certificate. The three null hypotheses are operationally
distinct and need not imply one another, yet each restricts the
effective input--output process to the same entanglement-breaking
class.
The certification problem therefore reduces from three
agent-specific adversarial alternatives to a single,
representation-independent channel bound.
Combining this reduction with the tetrahedral fidelity identity yields
the common tight threshold.
\begin{theorem}[Adversarial fidelity bound]
\label{thm:adversarial-bound}
In the single-qubit adversarial teleportation game with no quantum
communication from~\(A\) to \(B\), if sender nonuse~\(H_A\), receiver
nonuse~\(H_B\), or the separable-resource hypothesis~\(H_D\) holds, then
\begin{equation}
    P_{\mathrm{acc}}\leq\nicefrac23.
    \label{eq:adversarial-bound}
\end{equation}
The bound is tight.
\end{theorem}
\begin{proof}
By Lemma~\ref{lem:EB-reduction}, any one of the three stated conditions
implies that the induced channel \(\Lambda_{\omega}\) is entanglement
breaking. By Lemma~\ref{lem:tet-fidelity},
\begin{equation}
    P_{\mathrm{acc}}(\Lambda_{\omega})
    =
    \overline F(\Lambda_{\omega}).
\end{equation}

Let
\begin{equation}
    \Phi:=\ketbra{\Phi^+},
    \,
    \ket{\Phi^+}
    :=
    \frac{\ket{00}+\ket{11}}{\sqrt2},
\end{equation}
and let
\begin{equation}
    J_{\Lambda}
    :=
    (\mathds1\otimes\Lambda)(\Phi)
\end{equation}
be the normalised Choi state of a qubit channel \(\Lambda\). The
Haar-averaged fidelity is related to the entanglement fidelity by~\cite{HorodeckiHorodeckiHorodecki1999,Nielsen2002}
\begin{equation}
    \overline F(\Lambda)
    =
    \frac{2F_{\mathrm e}(\Lambda)+1}{3},
    \,
    F_{\mathrm e}(\Lambda)
    :=
    \bra{\Phi^+}J_{\Lambda}\ket{\Phi^+}.
    \label{eq:Favg-Fe}
\end{equation}
For an entanglement-breaking channel, \(J_{\Lambda}\) is separable~\cite{HorodeckiShorRuskai2003}.
The overlap of any separable two-qubit
state with a maximally entangled state is at most one half~\cite{HorodeckiHorodeckiHorodecki1999},
so
\begin{equation}
    F_{\mathrm e}(\Lambda)\leq\nicefrac12.
\end{equation}
Equation~\eqref{eq:Favg-Fe} therefore gives
\begin{equation}
    P_{\mathrm{acc}}
    =
    \overline F(\Lambda_{\omega})
    \leq
    \nicefrac23.
\end{equation}

The bound is attained by the entanglement-breaking dephasing channel
\begin{equation}
    \Lambda_Z(\rho)
    :=
    \bra0\rho\ket0\,\ketbra0
    +
    \bra1\rho\ket1\,\ketbra1,
    \label{eq:dephasing-MP}
\end{equation}
which is implemented by measuring the input in the computational basis,
communicating the one-bit outcome, and preparing the corresponding basis
state. Its entanglement fidelity is
\(F_{\mathrm e}(\Lambda_Z)=\nicefrac12\), so
Eq.~\eqref{eq:Favg-Fe} yields
\begin{equation}
    P_{\mathrm{acc}}(\Lambda_Z)=\nicefrac23.
\end{equation}
\end{proof}
Theorem~\ref{thm:adversarial-bound} is a soundness statement: every
strategy satisfying any one of the three null hypotheses is confined to
the same fidelity threshold, and the dephasing strategy shows that this
threshold cannot be lowered. Its contrapositive therefore gives the
resource claims certified by a violation of the bound.
\begin{corollary}[Agent-resolved certificate]
\label{cor:certificate}
In the single-qubit adversarial teleportation game,
\begin{equation}
    P_{\mathrm{acc}}>\nicefrac23
\end{equation}
certifies simultaneously that the resource supplied by \(D\) is
entangled and that both~\(A\) and~\(B\) operationally use their
respective \(D\)-supplied subsystems.
\end{corollary}
\begin{proof}
The claim is the contrapositive of
Theorem~\ref{thm:adversarial-bound} applied to the three agent-resolved
resource hypotheses.
\end{proof}
This agent-resolved interpretation is complementary to existing
resource- and channel-certification approaches. Nonclassical
teleportation witnesses can certify data incompatible with a separable
shared resource~\cite{CavalcantiSkrzypczykSupic2017}, while
trusted-input frameworks can certify non-entanglement-breaking channels
and underlying quantum resources despite limited trust in the
intervening devices~\cite{RossetBuscemiLiang2018,SupicEtAl2020,MaoEtAl2020}.
The present certificate instead resolves what the observed behaviour
implies about the operational use of the supplied resource by each
designated teleporting agent. Thus resource presence, sender use, and
receiver use become distinct claims that a single score can
simultaneously certify.

The tighter value~\(\nicefrac12\) arises for the more restrictive
class of information-oblivious strategies, in which the effective
output is independent of the input. Suppose therefore that the induced
channel is constant,
\(\Lambda(\rho)=\sigma\) for all~\(\rho\), with
\(\sigma\in\mathsf{D}(\mathscr{H}_T)\).
For uniformly distributed pure-qubit inputs,
\begin{align}
    \overline F(\Lambda)
    &=
    \int\isodiff\mu(\psi)\,
    \bra{\psi}\sigma\ket{\psi} \nonumber\\
    &=
    \tr\!\left[
        \sigma
        \int\isodiff\mu(\psi)\,\ketbra{\psi}
    \right] \nonumber\\
    &=
    \tr\!\left(\sigma\frac{\mathds1}{2}\right)
    =
    \nicefrac12,
    \label{eq:oblivious-bound}
\end{align}
where we used
\(\int\isodiff\mu(\psi)\ketbra{\psi}=\mathds1/2\), the first Haar moment
for a qubit. Thus every constant-output strategy has average fidelity
exactly~\(\nicefrac12\), irrespective of the state~\(\sigma\).

By contrast, \(\nicefrac23\) is the optimal fidelity over the full
entanglement-breaking adversarial class, which may extract classical
information about the input and use it to choose the output state.
Within \(H_A\) or \(H_B\), for example, if the announcement
probabilities are also input independent,
\(p(x|\rho)=p_x\), then
\begin{equation}
    \Lambda_\omega(\rho)=\sum_x p_x\sigma_x
\end{equation}
is a constant channel and the score reduces to~\(\nicefrac12\).
Thus the two thresholds correspond to different adversarial classes:
\(\nicefrac12\) to strategies conveying no information about the input
to the output, and \(\nicefrac23\) to the larger
entanglement-breaking class, which may convey classical but not quantum
information.

The agent-resolved certificate above establishes soundness:
exceeding~\(\nicefrac23\) excludes each adversarial null hypothesis.
A complementary question is
whether every entangled two-qubit resource can, in principle, violate
this threshold. For two-qubit states the answer is affirmative when
deterministic one-way LOCC preprocessing is allowed.
\begin{corollary}[Two-qubit completeness]
\label{cor:completeness}
Let \(\omega_{A'B'}\) be an arbitrary two-qubit resource state, and
allow deterministic one-way LOCC preprocessing of \(\omega_{A'B'}\)
before \(C\) chooses the private input to the adversarial teleportation
game. Then a protocol attaining
\begin{equation}
    P_{\mathrm{acc}}>\nicefrac23
    \label{eq:completeness}
\end{equation}
exists if and only if \(\omega_{A'B'}\) is entangled.
\end{corollary}
\begin{proof}
If \(\omega_{A'B'}\) is separable, deterministic LOCC preprocessing
preserves separability. Theorem~\ref{thm:adversarial-bound} therefore
implies \(P_{\mathrm{acc}}\leq\nicefrac23\).

Conversely, Verstraete and Verschelde showed that every entangled
two-qubit state admits trace-preserving LOCC processing that yields
teleportation fidelity strictly greater than \(\nicefrac23\), and that
the optimal processing can be implemented using one-way classical
communication~\cite{VerstraeteVerschelde2003}. Together with the
general relation between optimised teleportation fidelity and maximal
singlet fraction~\cite{HorodeckiHorodeckiHorodecki1999}, and
Lemma~\ref{lem:tet-fidelity}, this implies the existence of an allowed
preprocessed protocol satisfying Eq.~\eqref{eq:completeness}.
\end{proof}

The completeness direction of Corollary~\ref{cor:completeness} is a
known property of two-qubit entanglement~\cite{HorodeckiHorodeckiHorodecki1999,VerstraeteVerschelde2003}.
Our contribution is the converse adversarial certification structure:
the same threshold excludes each agent-resolved nonuse hypothesis as
well as every separable resource supplied by~\(D\).
\section{Robust and finite-sample certification}
\label{sec:robust}
The analysis so far assumes an ideal trusted certifier and exact
knowledge of the acceptance probability. An experimental certificate
must instead accommodate characterised preparation and measurement
errors as well as statistical fluctuations from finitely many trials.

For characterised preparation and measurement imperfections, let
\(\rho_j\) and \(Q_j\),
with \(0\leq Q_j\leq\mathds1\),
denote the actual prepared state and acceptance operator for input~\(j\), respectively, and define
\begin{align}
    P_{\mathrm{acc}}^C(\Lambda)
    &:=
    \frac14\sum_{j=0}^{3}
    \tr[Q_j\Lambda(\rho_j)],
    \label{eq:actual-acceptance}\\
    \epsilon_C
    &:=
    \frac14\sum_{j=0}^{3}
    \left(
        \nicefrac12\|\rho_j-\Pi_j\|_1
        +
        \|Q_j-\Pi_j\|_\infty
    \right).
    \label{eq:verifier-error}
\end{align}
For sequential trials, let \(\mathcal H_{i-1}\) denote the complete
classical record of all events preceding trial~\(i\), including the
certifier's previous input choices and measurement outcomes, the
announcements made by the teleporting agents, and any classical memory
retained by the adversarial devices.

The strategy used on trial~\(i\)
may depend arbitrarily on the portion of this history available to the
adversaries. Let \(Y_i\in\{0,1\}\) be the acceptance indicator for
trial~\(i\), with \(Y_i=1\) if \(C\) accepts and \(Y_i=0\) otherwise.
Under any null hypothesis, the single-trial bound holds conditionally
on every preceding history:
\begin{equation}
    \mathbb{E}[Y_i\mid\mathcal H_{i-1}]
    =
    \Pr(Y_i=1\mid\mathcal H_{i-1})
    \leq \nicefrac23+\epsilon_C.
    \label{eq:conditional-bound}
\end{equation}
This conditional bound is the key to allowing adaptive, non-i.i.d.
strategies: after subtracting the null threshold, the accumulated
acceptance excess forms a supermartingale with respect to the history
\(\{\mathcal H_i\}\), so a martingale concentration bound can be
applied.
\begin{corollary}[Robust finite-sample certificate]
\label{cor:robust}
If \(\Lambda\) is entanglement breaking, then
\begin{equation}
    P_{\mathrm{acc}}^C(\Lambda)
    \leq\nicefrac23+\epsilon_C.
    \label{eq:robust-threshold}
\end{equation}
For \(n\) sequential trials whose acceptance indicators \(Y_i\)
satisfy Eq.~\eqref{eq:conditional-bound},
\begin{equation}
    \Pr\!\left[
        \widehat P_n
        \geq\nicefrac23+\epsilon_C+\delta
    \right]
    \leq
    \exp(-2n\delta^2),
    \;
    \widehat P_n:=\frac1n\sum_{i=1}^nY_i,
    \label{eq:Azuma-Hoeffding}
\end{equation}
for every \(\delta>0\).
\end{corollary}
\begin{proof}
For each input~\(j\),
\begin{align}
    &\left|
        \tr[Q_j\Lambda(\rho_j)]
        -
        \tr[\Pi_j\Lambda(\Pi_j)]
    \right|
    \nonumber\\
    &\leq
    \nicefrac12\|\rho_j-\Pi_j\|_1
    +
    \|Q_j-\Pi_j\|_\infty.
\end{align}
This follows from contractivity of trace distance under CPTP maps and
the operator-norm bound~\cite{NC10}.
Hence,
\begin{align}
    P_{\mathrm{acc}}^C(\Lambda)
    &=
    \frac14\sum_{j=0}^{3}
    \tr[Q_j\Lambda(\rho_j)]
    \nonumber\\
    &\leq
    \frac14\sum_{j=0}^{3}
    \tr[\Pi_j\Lambda(\Pi_j)]
    \nonumber\\
    &\quad+
    \frac14\sum_{j=0}^{3}
    \left(
        \nicefrac12\|\rho_j-\Pi_j\|_1
        +
        \|Q_j-\Pi_j\|_\infty
    \right)
    \nonumber\\
    &=
    P_{\mathrm{acc}}(\Lambda)+\epsilon_C.
\end{align}
For an entanglement-breaking channel,
\(P_{\mathrm{acc}}(\Lambda)\leq\nicefrac23\), so
\begin{equation}
    P_{\mathrm{acc}}^C(\Lambda)
    \leq\nicefrac23+\epsilon_C,
\end{equation}
which proves Eq.~\eqref{eq:robust-threshold}.

Under the stated conditional single-trial bound, let
\begin{equation}
    Z_k
    :=
    \sum_{i=1}^{k}
    \left(
        Y_i-\nicefrac23-\epsilon_C
    \right).
\end{equation}
Then
\begin{equation}
\mathbb{E}[Z_k|\mathcal{H}_{k-1}]
\leq Z_{k-1},
\end{equation}
so $\{Z_k\}_{k=0}^n$ is a supermartingale: conditioned on the complete history of previous trials,
its expected value cannot increase.
This property is the sequential analogue needed here of the
usual concentration argument for independent trials.
As the
increments lie in intervals of width one, the Azuma--Hoeffding
martingale concentration bound~\cite{Azuma1967,Hoeffding1963} gives
\begin{equation}
    \Pr[Z_n\geq n\delta]
    \leq
    \exp(-2n\delta^2),
\end{equation}
which is Eq.~\eqref{eq:Azuma-Hoeffding}.
\end{proof}
For a sequence of \(n\) trials, the preceding robustness argument
applies conditionally on the history before each trial, provided that
the same~\(\epsilon_C\) upper-bounds the characterised certifier error
on every trial. Under any of the three adversarial null hypotheses, the
conditional probability of acceptance on each trial is therefore at
most~\(\nicefrac23+\epsilon_C\). Nevertheless, statistical
fluctuations can cause the observed acceptance frequency
\(\widehat P_n\) to exceed this threshold. The martingale concentration
bound quantifies the probability of such an apparent violation:
\begin{equation}
    \Pr\!\left[
        \widehat P_n
        \geq
        \nicefrac23+\epsilon_C+\delta
    \right]
    \leq
    \exp(-2n\delta^2).
\end{equation}
Thus, for any fixed excess~\(\delta>0\), the probability of observing
such a violation while a null hypothesis remains true decreases
exponentially with the number of trials. No assumption that the
adversarial strategies are independent or identically distributed
between trials is required: the agents may adapt their strategy from
one trial to the next on the basis of the entire preceding history,
provided that the conditional single-trial null bound continues to
hold.

The preparation-error characterisation must include all physical
degrees of freedom delivered to, or otherwise accessible by, \(A\).
In particular, a preparation side channel may encode information about
the private label~\(j\) in additional temporal, spectral, spatial, or
other modes~\cite{BourassaEtAl2022}. Such setting-dependent information
leakage could allow \(A\) to distinguish the certifier's nominal
preparations more accurately than is captured by their reduced states
on~\(S\), and would therefore fall outside the trusted-certifier model
unless it is included in the characterised preparation state.

\section{Discussion}
\label{sec:discussion}
We have formulated single-qubit teleportation certification as an
agent-resolved adversarial problem rather than as a comparison with
selected cheating circuits. The central structural result is that three
operationally distinct alternatives---nonuse of the supplied resource by
the sender, nonuse by the receiver, and supply of a separable
resource---all reduce the effective input-output process to an
entanglement-breaking channel.
They therefore obey the same tight fidelity bound,
\(P_{\mathrm{acc}}\leq\nicefrac23\).
Exceeding this threshold certifies not
only the presence of shared entanglement but also its operational use by
both teleporting agents within the specified communication architecture.

This interpretation separates the meaning of the familiar fidelity
benchmarks. The value~\(\nicefrac12\) characterises the stricter
information-oblivious class in which the output carries no dependence on
the input, whereas~\(\nicefrac23\) is optimal over the full
entanglement-breaking adversarial class. The numerical values therefore
do not represent competing notions of a single classical limit; they
correspond to different null hypotheses and hence to different
certification claims.

The certification claim relies on characterised operations performed by
the certifier~\(C\), rather than treating every device in the experiment
as an uncharacterised black box. Specifically, \(C\)'s state
preparations and final measurements are independently characterised,
and the input label~\(j\) is assumed to remain private from the other
agents except through the physical system supplied to
\(A\). Here ``trusted'' means that these characterisations, including
quantified imperfections, are accepted as part of the assumptions under
which the certification claim is made; it does not mean that \(C\)'s
operations are assumed ideal. By contrast, the internal actions of
\(A\), \(B\), and \(D\) need not be characterised and are unrestricted
within the specified communication architecture.

No ideality assumption is therefore imposed on the teleporting agents
or resource supplier: mixed resources, noisy measurements, decoherence,
and imperfect gates are encompassed by the arbitrary state, POVM, and
CPTP maps of the adversarial model. Imperfections in \(C\)'s
characterised preparations and measurements are incorporated through
the certifier-error parameter~\(\epsilon_C\): the robustness result bounds the
entanglement-breaking acceptance probability by~\(\nicefrac23+\epsilon_C\). The martingale
bound then quantifies the finite-sample significance of an observed
excess above this adjusted threshold without requiring the adversarial
strategies to be independent or identically distributed between
trials.

The characterisation of \(C\)'s preparation must include every physical
degree of freedom accessible to an adversary that could carry
information about the private label~\(j\). In particular, a preparation
side channel may encode such information in additional temporal,
spectral, spatial, or other modes~\cite{BourassaEtAl2022}. Whether such
a side channel is intentional or unintended is immaterial: if it
provides an adversary with information about~\(j\) beyond that contained
in the characterised preparation, the assumptions of the certification
model are violated.

The certification test requires only four tetrahedral qubit preparations
and the corresponding binary output tests.
Tetrahedral qubit ensembles and their measurements have been
demonstrated in optical experiments~\cite{ClarkeEtAl2001,HornEtAl2005},
making the trusted-certifier requirements experimentally accessible.

For two-qubit resources, the criterion becomes complete when suitable
deterministic one-way LOCC preprocessing is allowed: separable resources
cannot violate the threshold, whereas every entangled two-qubit resource
can in principle be processed to do so by established teleportation
results~\cite{HorodeckiHorodeckiHorodecki1999,
VerstraeteVerschelde2003}.
Beyond two-qubit resources, analogous completeness questions
depend on the relation between entanglement, singlet fraction, and
teleportation usefulness in higher dimensions and for more general
resource structures.
Extending the agent-resolved formulation to such settings, as well as
to less trusted certifiers and networked protocols, provides a natural
direction for future work.
\section{Conclusion}
\label{sec:conclusion}
We have shown that a teleportation fidelity becomes a certificate only
after the competing operational explanations of the observed score are
specified. For the agent-resolved adversarial game considered here,
sender nonuse, receiver nonuse, and supply of a separable resource all
reduce the induced channel to the entanglement-breaking class and hence
obey the same tight threshold \(P_{\mathrm{acc}}\leq\nicefrac23\).
Violation therefore certifies simultaneously that an entangled resource
was supplied and that both designated teleporting agents operationally
used their respective resource subsystems. This distinction between
resource presence and agent-resolved resource use gives the familiar
teleportation-fidelity threshold a direct operational certification
meaning.
\begin{acknowledgments}
I thank Nehad AttaElmanan AbdElrahim Mabrouk for her substantial
contributions to an earlier version of this project, undertaken as my
MSc student, including carrying out much of the initial work under my
supervision. The present article substantially reformulates and
extends that earlier work. I am grateful to her for the foundation her
work provided for the present study. I acknowledge that this work was
conducted on the traditional territory of the peoples of Treaty~7 in
Southern Alberta. This work was supported by the Natural Sciences and
Engineering Research Council of Canada (NSERC) under Discovery Grant
No.~RGPIN-2025-04242.
\end{acknowledgments}
\section*{Data Availability}
There are no publicly available research data or software supporting
this manuscript. Requests for further information or data should be
sent to the author.
\section*{Conflicts of Interest}
The author declares no conflict of interest.
\section*{AI Use Disclosure}
Assistance in developing and revising the present article, including
literature analysis, mathematical checking, and refinement of the
exposition, was provided by ChatGPT (OpenAI GPT-5.6 Sol).
\bibliographystyle{apsrev4-2}
\bibliography{references}
\end{document}